\documentclass[runningheads]{llncs}
\usepackage[T1]{fontenc}
\usepackage{amsmath}
\usepackage{float}
\usepackage{appendix}
\DeclareMathOperator*{\argmax}{arg\,max}
\DeclareMathOperator*{\argmin}{arg\,min}
\usepackage{graphicx}
\usepackage{algorithm}

\usepackage{algorithmic}

\usepackage{amssymb}  

\usepackage{amsthm}
\newtheorem{thm}{Theorem}
\theoremstyle{definition}
\newtheorem{defn}{Definition}
\newtheorem{result}{Result}
\begin{document}
\title{Approximating EFX through a New Notion of Fairness\thanks{An earlier version of this paper appeared in TAMC 2025. In the conference version, the proof of the three-agent result did not establish the claimed $(3+\sqrt{19})/2$-EFX-or-$1.24$-PROP guarantee in the all-large-agent case. Here we weaken the EFX factor to $(4+\sqrt{19})/2$ and add an argument based on Zhou and Wu. We also revise Equal Divide to handle zero thresholds and non-tight item bounds, and correct the first split and reverse-comparison analysis in Algorithm 3.}}
%
%

%
\author{Rui Dai\inst{1} \and
Yuxuan Wang\inst{1} \and
Zhengyang Liu\inst{1} \and Zihe Wang\inst{2}}
\institute{Beijing Institute of Technology \email{dairuircs@gmail.com, zhengyang@bit.edu.cn}\and Renmin University of China \email{wang.zihe@ruc.edu.cn}}
%

%
\maketitle              
\begin{abstract}
This paper addresses the fair division of indivisible chores in the additive setting. We propose a polynomial-time algorithm that guarantees either a $4.18$-EFX or $1.24$-proportional allocation for three agents. Additionally, we introduce a new fairness concept called discrete perfect (DP), which applies to chore allocations. We prove the existence of DP for two agents by providing an efficient algorithm and extend this by proposing an algorithm that approximates DP for the general case with $n$ agents. We believe the DP concept holds independent value and could have broader applications.

\end{abstract}
\section{Introduction}

 With the rise of e-commerce, the topic of fair division has been extensively studied over the past few decades. In the regime of fair division, we study how to distribute a bundle of items among multiple agents in a way that is considered fair according to certain criteria. Note that agents may have totally different valuations to the items. Besides, the items are named {\em goods} when the valuation functions are positive and {\em chores} otherwise. Many works have introduced various notions to delineate the concept of fairness. 

Among all the notions, {\em envy-freeness} (EF)~\cite{foley1966resource} is the most original and well-studied one. An allocation is called envy-free if each agent believes she has received at least as much value as anyone else. {\em Proportionality} (PROP)~\cite{steinhaus1948the} is another criteria from fair division, similar to envy-freeness, but with a distinct focus on ensuring that each agent receives at least their ``fair share'' of the total value. When the items are infinitely divisible, \cite{ALON1987247} guaranteed the existence of EF and PROP allocations. For indivisible items, however, it is not the case, even for two agents with one item. Therefore, \cite{lipton2004approximately} made a relaxation named {\em envy-freeness up to one item} (EF1), which means that the envy between agents can be eliminated by removing a specified item. Surprisingly, the EF1 allocations can be found for goods~\cite{lipton2004approximately},  chores and even the mixture of goods and chores~\cite{bhaskar2021approximate}, respectively. 

Another stronger relaxation to EF is {\em envy-freeness up to any item} (EFX)~\cite{gourves2014near,caragiannis2019unreasonable}. We say an allocation is EFX if the envy between agents can be eliminated by removing any item, which can reduce some extreme unfairness that EF1 leads to. 
Unlike the universal existence of EF1, whether EFX exists in general is still a challenging problem. For goods, many works had positive results under specific instances or with some approximations (see Section~\ref{sec:related}). For chores, Christoforidis~\cite{christoforidis2024pursuit} gave a counter example that an EFX allocation for chores need not exist under general valuation functions. Exploring specific cases of EFX for chores and seeking improved approximate EFX allocations are promising avenues for future research. Recently, for the general additive valuations, Zhou~\cite{ZHOU2024104037} obtained a $(2+\sqrt{6})$-approximate EFX allocation for three agents and a $(3n^2-n)$ approximate EFX allocation for $n$ agents. In this paper, we study related approximation guarantees.
\subsection{Main Results}

In this paper, we first introduce a new notion of relaxation named Discrete Perfect (DP) Partition to ensure a more comprehensive fair division status. This notion concentrates on the global fairness of an allocation that makes all the agents suppose the allocation is fair, which is much more comprehensive than the other notions where fairness only happens when agents compare themselves to the others. For the case with two agents, we propose a novel polynomial-time algorithm to obtain DP. For cases with more than three agents, we prove that there exists a $2n(n-1)$-DP. 

\begin{result}
(Theorem 1). For any instance $\langle [2],M,C\rangle $ whose disutility functions are all additive, there is a polynomial algorithm that computes a DP partition.
\end{result}

\begin{result}
(Theorem 2). For any instance $\langle [n],M,C\rangle $ whose disutility functions are all additive, there is an algorithm that computes a $2n(n-1)$-DP partition.
\end{result}

Moreover, we propose a novel algorithm to obtain a $\frac{1+4\beta}{1-5\beta}$-EF allocation of indivisible chores for three agents with $c_i(M)>0$ for every $I$ and $\beta<1/5$, where $\beta= \max_{i\in [n],e\in M} \frac{c_i(e)}{c_i(M)}$. And thus, we come up with another novel polynomial-time algorithm that computes either a $\frac{4+\sqrt{19}}{2}<4.18$-EFX allocation or $\frac{2\sqrt{19}-5}{3}<1.24$prop allocation, a disjunction that differs from the pure EFX guarantee of \cite{ZHOU2024104037}. \\
\\
Another result is a combination of EFX and PROP, as we believe that PROP is sufficiently robust to serve as a complement to EFX. A similar approach is also demonstrated in Theorem 2 of \cite{akrami2023fair}, where the authors introduced a polynomial-time algorithm that computes either a tEFX allocation or a proportional allocation for any instance involving three agents.

\begin{result}
(Theorem 3). For any instance $\langle [3],M,C\rangle$ with additive disutilities, $c_i(M)>0$ and $\frac{c_i(e)}{c_i(M)}\leq\beta<1/5$ for all $i\in[3]$ and $e\in M$, there is a polynomial-time algorithm that computes a $\frac{1+4\beta}{1-5\beta}$-EF allocation.
\end{result}

\begin{result}
(Theorem 4). For any instance $\langle [3],M,C\rangle $ whose disutility functions are all additive, there is a polynomial algorithm that computes either a $\frac{4+\sqrt{19}}{2}<4.18$-EFX allocation or $\frac{2\sqrt{19}-5}{3}<1.24$prop allocation.
\end{result}

\subsection{Related Work}
\label{sec:related}
\paragraph{EFX for goods.} For goods, Plaut~\cite{plaut2020almost} showed that EFX allocations always exist for two agents with general valuation functions and any number of agents with identical ordering (IDO) valuation functions. As a breakthrough work, Chaudhury~\cite{chaudhury2024efx} demonstrated the existence of EFX allocations on goods among three additive agents. Akrami~\cite{akrami2023efx} generalized this result to nearly general valuations. For the cases with more agents under additive valuation functions, there are multiple works that study partial EFX allocations. Chaudhury~\cite{chaudhury2021alittle} showed the existence of an EFX allocation while leaving at most $n - 1$ items unallocated. Berger~\cite{berger2022almost} constructed an EFX allocation of four agents exist while leaving one item unallocated. Chan~\cite{chan2019maximin} and plaut~\cite{plaut2020almost} independently found a $\frac{1}{2}$-EFX allocation and \cite{amanatidis2020multiple} showed a $0.618$-EFX one. Very recently, \cite{amanatidis2024pushing} improved the approximation ratio to $\frac{2}{3}$ under specific instances. There are also some other studies concentrating on special instances like small numbers of items~\cite{mahara2024extension}, two types of items~\cite{gorantla2023fair}, lexicographic preference~\cite{hosseini2021fair}, two valuation types~\cite{mahara2023existence}, EFX in graphs~\cite{christodoulou2023fair} and binary valuations~\cite{halpern2020fair,amanatidis2021maximum,benabbou2021finding}.

\paragraph{EFX for chores.} The first major concern for chores is whether EFX exists in a general setting. Christoforidis~\cite{christoforidis2024pursuit} answered this question with a negative result by giving a counter example. However, there are still a few studies concentrating on some special instances, e.g., inctances with small number of chores~\cite{kobayashi2023efx}, IDO instances~\cite{li2022almost}, binary instances~\cite{tao2023existence}, instances with two types of chores~\cite{aziz2023fair}, instances with leveled preferences~\cite{gafni2023unified} and dichotomous valuation instances~\cite{kobayashi2023efx}. The work most closely related to ours is \cite{ZHOU2024104037}. For general additive valuations, they obtained a $(2+\sqrt{6})$-approximate EFX allocation for three agents and a $(3n^2-n)$ approximate EFX allocation for more agents. In \cite{ZHOU2024104037}, they classify all items into two categories: large items and small items. They then apply different algorithms to address the allocation of large and small items separately. In this paper, we propose a new algorithm that achieves a better EFX allocation than \cite{ZHOU2024104037}, especially when the items are relatively small.

\paragraph{Other notions of relaxation.} Apart from EFX, there are also several notions of fair division. The notion of EF1 originates in the work of \cite{lipton2004approximately}. For chores, Bhaskar~\cite{bhaskar2021approximate} proved EF1 allocations are known to exist and are able to be computed in polynomial-time. The concept of Maximin Share (MMS) was first introduced in \cite{budish2011combinatorial}. \cite{aziz2017algorithms} showed that MMS allocations are not guaranteed to exist for indivisible chores, and \cite{huang2023reduction} showed the best approximation ratio at $\frac{13}{11}$. There are also many other fairness notions. \cite{caragiannis2019unreasonable} introduced the notion of PMMS, \cite{moulin2019fair} introduced the notion of PROPX for chores, and \cite{barman2018groupwise} introduced two new fairness notions named GMMS and EFL. It remains unknown that whether there are other notions that provide better approximations to delineate fair division.

\subsection{Paper Outline}

The remaining parts of this paper are outlined below. We will introduce the formal model and relevant definitions in Section~\ref{sec:prel}. Section~\ref{sec:dpp} proposes our definition of the new relaxation notion, together with some approximation results we obtained through a novel algorithm. Section~\ref{sec:beta} shows an important intermediate result. And in Section~\ref{sec:fd3} we show improved approximations under additive valuation functions.

\section{Preliminaries}
\label{sec:prel}
In the rest of this paper, we will focus exclusively on fair division for chores.
An instance of fair division with indivisible chores can be represented by a tuple $\langle N,M,C\rangle$, where $N=[n]$ represents the set of agents, $M=\{e_1,e_2,\ldots,e_m\}$ represents the set of chores, and $C=(c_1(\cdot),c_2(\cdot),c_3(\cdot),\ldots,c_n(\cdot))$ is the set of disutility functions, where $c_i:2^M \to R_{\geq 0}$ is the disutility function for agent $i$. A disutility function $f$ is said to be additive if $f(S)=\sum\limits_{e\in S}f(e),\forall S \subseteq M$. For ease of notation, we use $e$ instead of $\{e\}$ for an item $e$.
In order to allocate items to agents fairly, we first introduce some well-known fariness notions.
 An allocation is represented by a $n$-partition $X=(X_1,X_2,\ldots,X_n)$ where $X_i \cap X_j = \emptyset,\forall i \neq j$ and $\bigcup\limits_{i \in [n]}X_i = M.$\\
Envy-freeness might be the first concept of fairness that comes to mind. That is, every agent feels that she receives at most as much burden as any other one.

\begin{defn}[EF]
 For an instance $\langle N,M,C\rangle$, an allocation $X$ is called {\em envy-free} (EF) if for any $i,j\in[n],i \neq j,c_i(X_i) \leq c_i(X_j)$.
\end{defn}

However, since envy-freeness is too strong to always be satisfiable, we relax it to obtain other fairness notions. EF1 is such a weaker form of envy-freeness.

\begin{defn}[EF1]
For an instance $\langle N,M,C\rangle$, an allocation $X$ is called {\em envy-free up to one item} (EF1) if for any $i, j \in [n],i \neq j$, either $X_i=\emptyset$ or there exists an item $e$ in $X_i$ such that $c_i(X_i\setminus e) \leq c_i(X_j)$.
\end{defn}
For any general instance $\langle N,M,C\rangle $, there always exists an EF1 allocation~\cite{Markakis2017ApproximationAA}. Therefore, we investigate the EFX allocation, which is stronger than EF1 but weaker than EF.

\begin{defn}[EFX]
For an instance $\langle N,M,C\rangle $, an allocation $X$ is called {envy-free up to any item} (EFX) if for any $i,j\in [n] ,i \neq j$ and any item $e \in X_i$, we still have that $c_i(X_i\setminus e) \leq c_i(X_j)$.
\end{defn}
It remains an open question whether EFX allocations exist in general settings with additive disutilities. Therefore, a promising approach we can do is to introduce an approximate solution concept to EFX.

\begin{defn}[$\alpha$-EFX]
    For an instance $\langle N,M,C\rangle $, an allocation $X$ is called $\alpha$-EFX if for any $i,j\in [n] ,i \neq j$ and any item $e \in X_i$, we have $c_i(X_i\setminus e) \leq \alpha c_i(X_j)$. If for a pair of $i,j \in [n], i\neq j$, for all $e\in X_i, c_i(X_i\setminus e) \leq \alpha c_i(X_j)$, agent $i$ is said to be $\alpha$-EFX towards agent $j$.
\end{defn}
Similarly, we can also define approximate envy-freeness.
Another crucial property related to our work is proportionality.

\begin{defn}[PROP]
    For an instance $\langle N,M,C\rangle $, an allocation $X$ is called {\em proportional} if for any agent $i$, we have that $c_i(X_i) \leq \frac{c_i(M)}{n}$.
\end{defn}
However, as with envy-freeness, proportionality may not always be achievable, so we also consider the approximated version.

\begin{defn}[$\alpha$-PROP]
    For an instance $\langle N,M,C\rangle$, an allocation $X$ is called $\alpha$-proportional iff. for all agent $i$, $c_i(X_i) \leq \alpha \cdot \frac{c_i(M)}{n}$.
\end{defn}

For those approximation ratio $\alpha$, the smaller $\alpha$ indicates better fair allocation.\\
\\

\section{Discrete Perfect Partition}
\label{sec:dpp}
    In this section, we present a new notion of fairness: \textit{discrete perfect partition} (DP partition).
    \begin{defn}[DP partition]
    For an instance $\langle N,M,C\rangle $, let $b_i=\max\{c_i(e):e \in M \}$, a partition $X=(X_1,X_2,\ldots,X_n)$ is called \textit{discrete perfect} if for any $i,j,k\in [n]$, we always have that $|c_i(X_j)-c_i(X_k)|\leq b_i$.
\end{defn}
    Unlike the envy-freeness and proportionality, this notion focuses on global fairness. That is, each bundle should be allocated as equally as possible. In Sections~\ref{sec:beta} and~\ref{sec:fd3}, we will show that this notion could help us find an EF or prop allocation.
    However EF is not stronger than DP, that is, we cannot convert to a DP allocation from an EF one. Given an instance described as table~\ref{tab:my_label1}, an EF allocation would assign item $c$ to agent 1 and items $a$ and $b$ to agent 2, but it is not a DP partition.
    
    \begin{table}
        \centering
        \begin{tabular}{|c|c|c|}
        \hline
            items & $c_1(\cdot)$ & $c_2(\cdot)$ \\
            \hline
             a& 5 & 0 \\
             b& 5 & 0\\
             c& 1 & 1\\
                         \hline
        \end{tabular}
        \caption{An example: two agents with three chores.}
        \label{tab:my_label1}
    \end{table}
    Similarly with envy-freeness, \textit{discrete perfect} is also too strong to be satisfied in some instances, and approximated $\alpha$-DP comes.
    \begin{defn}[$\alpha$-DP]
    For an instance $\langle N,M,C\rangle $, let $b_i=\max\{c_i(e):e \in M \}$, a partition $X=(X_1,X_2,\ldots,X_n)$ is called $\alpha$-DP if for any $i,j,k\in [n]$, we have $|c_i(X_j)-c_i(X_k)|\leq \alpha b_i$.
\end{defn}

    Here, we present our first result:
    \begin{thm}
    For any instance $\langle [2],M,C\rangle $ whose disutility functions are all additive, there is a polynomial algorithm that computes a DP partition.
\end{thm}
To find this valid partition, we propose a greedy algorithm by sorting all the items according to $f_1(\cdot)$, preserving an interval from left to right until we find a valid partition.
\subsubsection{Equal divide algorithm}
Given 2 disutility functions $f_1$ and $f_2$, the output is a partition of $S$, i.e. two sets $U,V$ where $U \cap V= \emptyset,U\cup V=S$, satisfying the condition below:
\begin{align*}
f_1(U) &\in\left[\frac{f_1(S)-b_1}{2},\frac{f_1(S)+b_1}{2}\right],\\
f_2(V) &\in\left[\frac{f_2(S)-b_2}{2},\frac{f_2(S)+b_2}{2}\right],
\end{align*}
where $b_i$ is the maximum value of $f_i(e)$ for all $e \in S$.\\
\\
\textit{Equal divide} algorithm is presented in Algorithm~\ref{alg:equal-divide}. And we show that this algorithm gives a valid partition in Appendix A.
\begin{algorithm}[!htbp]
\caption{Equal divide\\ \textbf{Input}: two additive disutility functions $f_1$ and $f_2$, a set of items $S=(e_1,e_2,\ldots,e_m)$ where $\forall i \in [2],e\in S,f_i(e) \leq b_i$\\
\textbf{Output}: a partition of $S$, i.e. two sets $U,V$ where $U \cap V= \emptyset,U\cup V=S$}
\label{alg:equal-divide}

\begin{algorithmic}[1] 
\STATE \textbf{if} $S=\emptyset$ \textbf{then return} $(\emptyset,\emptyset)$.
\STATE Set $b_1\gets\max_{e\in S} f_1(e)$.
\STATE \textbf{if} $f_1(S)=b_1$ \textbf{then} take any ordering of $S$, let $U$ be the shortest prefix (possibly empty) with $f_2(U)\ge (f_2(S)-b_2)/2$, and \textbf{return} $(U,S\setminus U)$.
\STATE sort all the items according to $f_1(e)$, i.e. $f_1(e_1) \leq f_1(e_2) \leq \cdots\leq f_1(e_m)$
\FOR{$j=1 \to m$}
\IF {$f_1(\bigcup\limits_{t=1}^je_t)\ge\frac{f_1(S)-b_1}{2}$}
\STATE break
\ENDIF
\ENDFOR

\STATE Let $i=1$
\WHILE{True}
\IF{$f_2(\bigcup\limits_{t=i}^j e_t) \in [\frac{f_2(S)-b_2}{2},\frac{f_2(S)+b_2}{2}]$}
\STATE \textbf{return} $U=\bigcup\limits_{t=i}^j e_t,V=S\setminus U$
\ENDIF
\IF{$f_1(\bigcup\limits_{t=i+1}^j e_t)<\frac{f_1(S)-b_1}{2}$}
\STATE Let $j=j+1$
\ENDIF
\STATE Let $i=i+1$
\ENDWHILE 
\end{algorithmic}
\end{algorithm}

Applying equal divide with $f_1=c_1$ and $f_2=c_2$ proves Theorem 1: additivity gives $|c_i(X_1)-c_i(X_2)|\leq b_i$ for $i\in[2]$.

However, can we obtain DP partition for general $n>2$? 

\begin{thm}
    For any instance $\langle [n],M,C\rangle $ whose disutility functions are all additive, there is an algorithm that computes a $2n(n-1)$-DP partition.
\end{thm}
\begin{proof}
If $m=0$, the all-empty partition satisfies the claim. Assume $m>0$ and place item $e_j$ on $I_j=[(j-1)/m,j/m]$. Define the finite nonatomic measure $\mu_i(A)=m\sum_{j=1}^m c_i(e_j)\,|A\cap I_j|$, whose total is $c_i(M)$. By Theorem 1.2 of \cite{ALON1987247}, normalizing nonzero measures and omitting zero measures, at most $n(n-1)$ cuts split $[0,1]$ into $n$ families $F_1,\ldots,F_n$ with $\mu_i(F_j)=c_i(M)/n$ for every $i,j$. Assign each uncut item to its family and each cut item to any family meeting it. At most $n(n-1)$ items are cut, so $|c_i(X_j)-c_i(M)/n|\leq n(n-1)b_i$ and hence $|c_i(X_j)-c_i(X_k)|\leq 2n(n-1)b_i$. For these piecewise-constant measures, a split can be found by enumerating cut intervals and family assignments and solving the corresponding linear feasibility systems; no polynomial-time bound is claimed.
\end{proof}
For $n=2$, Theorem 2 gives a $4$-DP partition, while Theorem 1 gives a DP partition. Table~\ref{tab:my_label2} shows that a DP partition need not exist for $n=3$.
\begin{table}
        \centering
        \begin{tabular}{|c|c|c|c|}
        \hline
            items & $c_1(\cdot)$ & $c_2(\cdot)$ & $c_3(\cdot)$ \\
            \hline
$e_1$ & 1 & 1 & 0 \\
$e_2$ & 1 & 0 & 1 \\
$e_3$ & 0 & 1 & 1 \\
$e_4$ & 1 & 1 & 1 \\
\hline
        \end{tabular}
        \caption{an instance that has no DP partition}
        \label{tab:my_label2}
    \end{table}
In Table~\ref{tab:my_label2}, each $c_i(M)=3$ and $b_i=1$. A DP partition must give every bundle cost 1 for every agent. The bundle containing $e_4$ cannot contain another item, while no two of $e_1,e_2,e_3$ can share a bundle; this requires four bundles, a contradiction.

\section{$\frac{1+4\beta}{1-5\beta}$-EF Allocation}
\label{sec:beta}
Then we present our third result. In this result, we discuss the existence of approximation EF when the items are all relatively small with the help of the existence of \textit{discrete perfect partition}.
\begin{thm}
For any instance $\langle [3],M,C\rangle$ whose disutility functions are additive, with $c_i(M)>0$ and $\frac{c_i(e)}{c_i(M)}\leq\beta<1/5$ for all $i\in[3]$ and $e\in M$, there is a polynomial-time algorithm that computes a $\frac{1+4\beta}{1-5\beta}$-EF allocation.
\end{thm}
Since approximate envy-freeness is scale free, we can normalize all disutility function, which is replacing every $c_i(e)$ with $\frac{c_i(e)}{c_i(M)}$. After normalization, for all $i \in [n]$, $c_i(M)=1$.

Although we are discussing chores scenario, we are going to utilize \textit{Round Robin} algorithm to generate EF1 allocation for goods~\cite{Markakis2017ApproximationAA}.
\begin{algorithm}[!htbp]
\caption{Round Robin\\ \textbf{Input:} 3 value functions $v_1,v_2,v_3$, goods set $M$ \\ \textbf{Output}: EF1 allocation}
\label{alg:round}

\begin{algorithmic}[1] 
\STATE $i=1$; $X_1=X_2=X_3=\emptyset$
\WHILE{$M$ is not $\emptyset$}
\STATE Choose $e\in\argmax_{g\in M}v_i(g)$; $X_i=X_i\cup\{e\}$; $M=M\setminus\{e\}$
\STATE $i=(i\bmod 3)+1$
\ENDWHILE

\STATE \textbf{return} $X$

\end{algorithmic}
\end{algorithm}

The idea that we use goods scenario is that EF1 for goods help agents to select those items with large disutility, and those selected items should be allocated to other agents to increase others' disutility. However, we want to allocate the only one bundle to other two agents. Then we use the DP partition we proposed in the previous section.

Here, we present Algorithm~\ref{alg:beta-EF}  for computing a $\frac{1+4\beta}{1-5\beta}$-EF allocation in this case. The correctness of this algorithm is shown in Appendix B.
\begin{algorithm}[!htbp]
\caption{Compute $\frac{1+4\beta}{1-5\beta}$-EF for no large agent\\ \textbf{Input}: 3 disutility functions $c_1,c_2,c_3$, chores set $M$\\
\textbf{Output}: An $\alpha$-EFX allocation.}
\label{alg:beta-EF}

\begin{algorithmic}[1] 
\STATE $A_1,A_2,A_3=RoundRobin(c_1,c_2,c_3,M)$
\STATE $S_2,S_1=equaldivide(A_1,c_1,c_3)$
\IF{$c_2(S_1)<c_2(S_2)$}
\STATE swap($S_1$,$S_2$)
\ENDIF
\STATE $S_4,S_3=equaldivide(A_2,c_2,c_1)$
\IF{$c_3(S_3)<c_3(S_4)$}
\STATE swap($S_3$,$S_4$)
\ENDIF
\STATE $S_6,S_5=equaldivide(A_3,c_3,c_2)$
\IF{$c_1(S_5)<c_1(S_6)$}
\STATE swap($S_5$,$S_6$)
\ENDIF
\STATE \textbf{return} Agent 1:$S_3 \cup S_6$, Agent 2: $S_2 \cup S_5$, Agent 3: $S_1 \cup S_4$

\end{algorithmic}
\end{algorithm}

\section{Fair Division For Three Agents}
\label{sec:fd3}
In this section, we use the result above to obtain an almost EFX allocation.
\begin{thm}
For any instance $\langle [3],M,C\rangle $ whose disutility functions are all additive, there is a polynomial algorithm that computes either a $\frac{4+\sqrt{19}}{2}<4.18$-EFX allocation or $\frac{2\sqrt{19}-5}{3}<1.24$prop allocation.
\end{thm}

If $c_i(M)=0$ for some agent $i$, assigning all chores to $i$ is EF and proportional. Otherwise, similar to the previous section, we can assume $c_i(M)=1$.
We introduce another notion $\sigma_i()$, where $\sigma_i(j)$ represents the $j$-th largest item for $c_i()$. Hence, $c_i(\sigma_i(1)
) \geq c_i(\sigma_i(2))\geq\cdots\geq c_i(\sigma_i(m))$.

Now, we give some indispensable definition to distinguish different types of items.

\begin{defn}
If $c_i(e) \geq \beta$, $e$ is said to be large for agent $i$.
\end{defn}

\begin{defn}
    If $c_i(\sigma_i(1)) \geq \beta$, agent $i$ is said to be a large agent, otherwise, agent $i$ is said to be a small agent.
\end{defn}

Here, $\beta=\frac{\sqrt{19}-4}{3}$, and we also set $\alpha=\frac{3+\sqrt{19}}{2}$ in this section. Actually, we have $\frac{1+4\beta}{1-5\beta}=\frac{1-\beta}{2\beta}=\alpha$.

Then for any instance $\langle [3],M,C\rangle $, there are three cases:
\begin{itemize}
    \item There is no large agent.
    \item There is only one or two large agents.
    \item All the agents are large agents.
\end{itemize}
For the situations above, we will present the algorithm respectively.
\paragraph{All agents are large.} Let $\rho=1/(2\beta)=(4+\sqrt{19})/2$. If $m<3$, give each item to a different agent. Otherwise, if for some $i$ we have $c_i(M\setminus\{\sigma_i(1),\sigma_i(2)\})\leq \rho c_i(\sigma_i(2))$, give the remainder to $i$ and the two singletons to the other agents; this is $\rho$-EFX. In the remaining instances, apply the construction and proof of Lemma 3.5 in \cite{ZHOU2024104037}. Its inequalities apply with our parameters: $\beta<1/8$, $\rho=1/(2\beta)$, and $\rho\geq(3+\sqrt{17})/2$. The coincident-largest-items case and the distinct-largest-items case therefore both yield a $\rho$-EFX allocation in polynomial time.

\paragraph{There is no large agent.}
In this case, $c_i(e) \leq \beta$ for all agents and items. Then, in the previous section, we can obtain a $\frac{1+4\beta}{1-5\beta}=\alpha$ allocation.

\paragraph{There is one or two large agent.}
W.l.o.g. let agent 1 be the small agent and agent 2 the large one. 

\cite{li2022almost}~proved that when agents have identical disutility functions, an EFX allocation exists and can be computed in polynomial time. The algorithm is presented in Algorithm~\ref{alg:EFX-identical}, and in the beginning of Algorithm~\ref{alg:algorithm1}, we will use Algorithm~\ref{alg:EFX-identical} to obtain an allocation that is EFX towards agent 1.

\begin{algorithm}[!htbp]
\caption{EFX-Identical\\ \textbf{Input}: one single disutility function $c$, chores set $M$, agents $[n]$\\
\textbf{Output}: EFX allocation}
\label{alg:EFX-identical}

\begin{algorithmic}[1] 
\STATE $X_i=\emptyset$ for all $i\in[n]$
\WHILE{$M\neq\emptyset$}
\STATE Choose $e\in\argmax_{g\in M}c(g)$
\STATE Choose $i\in\argmin_{j\in[n]}c(X_j)$
\STATE $X_i=X_i\cup\{e\}$; $M=M\setminus\{e\}$
\ENDWHILE

\STATE \textbf{return} $X$

\end{algorithmic}
\end{algorithm}

If there is an item $e$ such that $c_2(e) \geq \beta$ and $c_3(e) \geq \beta$, then we can obtain a $\frac{1-\beta}{2\beta}$-EFX allocation easily by algorithm 5.
\begin{algorithm}[!htbp]
\caption{$\frac{1-\beta}{2\beta}$-EFX allocation for special case}
\label{alg:algorithm1}
\begin{algorithmic}[1] 
\STATE $X_1=e$
\STATE $M'=M\setminus e$
\STATE $S,T=\mathrm{EFX}$-$\mathrm{Identical}(c_2(),M',[2])$
\STATE Let $X_3$ pick his favorite bundle in $S,T$; let $X_2$ be the other bundle

\STATE \textbf{return} $X$

\end{algorithmic}
\end{algorithm}
\cite{ZHOU2024104037} has shown that this algorithm yields a $\frac{1}{2\beta}$-EFX allocation, but we show that it is actually a $\frac{1-\beta}{2\beta}$-EFX allocation.
After this algorithm, agent 1 is EFX towards other 2 agents because he has got only one item. 
For agent 3, $c_3(X_3) \leq \frac{c_3(M')}{2}\leq \frac{1-\beta}{2}$, since he picked favorite bundle between $S,T$, he doesn't envy agent 2. As for agent 1, since $\frac{c_3(X_3)}{c_3(X_1)}\leq \frac{\frac{1-\beta}{2}}{\beta}=\frac{1-\beta}{2\beta}$, then agent 3 is $\frac{1-\beta}{2\beta}$-EFX towards agent 1.
If $X_2=\emptyset$, agent 2's EFX conditions are immediate. Otherwise, let $e'\in\argmin_{e\in X_2}c_2(e)$. Since $S,T$ are EFX for $c_2$, $c_2(X_2\setminus\{e'\})\leq c_2(X_3)$ and also $\leq c_2(X_2)$. Thus $c_2(X_2\setminus\{e'\})\leq c_2(M')/2\leq(1-\beta)/2$. As $c_2(X_1)\geq\beta$, agent 2 is $\frac{1-\beta}{2\beta}$-EFX towards agent 1 and EFX towards agent 3.
Since $\alpha=\frac{1-\beta}{2\beta}$, we obatin an $\alpha$-EFX allocation in this case.

Now, we can assume that for all items that are large for agent 2, they are small to agent 3. We propose Algorithm 6 for this case to obtain either an $\alpha$-EFX or $1+2\beta$-prop allocation.
\begin{algorithm}[!htbp]
\caption{$\alpha$-EFX or $1+2\beta$-prop allocation\\ \textbf{Input}: an instance $\langle[3],M,C\rangle$\\
\textbf{Output}: $\alpha$-EFX allocation or $(1+2\beta)$-prop allocation}
\label{alg:algorithm2}

\begin{algorithmic}[1] 
\STATE $S_1,S_2,S_3=\mathrm{EFX}$-$\mathrm{Identical}(c_1,M)$
\STATE Let $u=\argmin_u(c_2(S_u))$
\STATE Let $v=\argmin_v(c_3(S_v))$
\IF{$u \neq v$}
\STATE Let $X_1=M\setminus (S_u\cup S_v)$
\STATE Let $X_2=S_u$
\STATE Let $X_3=S_v$
\STATE \textbf{return} $X$
\ELSE
\IF{$c_2(S_u) \geq \beta$}
\STATE Let $X_2\in\argmin_{S\in\{S_1,S_2,S_3\}\setminus\{S_u\}}c_2(S)$
\STATE Let $X_3=S_u$
\STATE Let $X_1=M\setminus(X_2\cup X_3)$
\STATE \textbf{return} $X$
\ELSE
\STATE Let $e$ be a large item for agent 2. Let $w$ be the index with $e\in S_w$, and let $S'=S_w$ denote its value before the transfer.
\STATE Let $S_t = \arg\min_{S \in \{S_1, S_2, S_3\} \setminus \{S_u\}} c_3(S)$
\IF{$c_3(S_u)+c_3(e)\geq 3(c_3(S_t)-c_3(e))$}
\STATE Let $X_2=S_u$
\STATE Let $X_3=S_t$
\STATE Let $X_1=M\setminus (S_u\cup S_t)$
\STATE \textbf{return} $X$
\ELSE
\STATE $S_w\gets S_w\setminus\{e\}$
\STATE $S_u\gets S_u\cup\{e\}$
\STATE Let $X_2=\arg\min_{S \in \{S_1, S_2, S_3\} \setminus \{S_u\}} c_2(S)$
\STATE Let $X_3=S_u$
\STATE Let $X_1=M\setminus(X_2\cup X_3)$
\STATE \textbf{return} $X$
\ENDIF
\ENDIF
\ENDIF

\end{algorithmic}
\end{algorithm}
The correctness of this algorithm is shown in Appendix C.

\section{Conclusion}
In this paper, we propose an innovative notion of fairness, termed the \textit{discrete perfect partition}, which we use to achieve an almost envy-free allocation. We demonstrate the existence of a DP partition for two agents and extend this to show the existence of a $2n(n-1)$-DP partition in the general case involving $n$ agents. Based on the existence of a DP partition for two agents, we propose an efficient algorithm that provides an almost envy-free allocation for three agents when the items are relatively small. Furthermore, we combine this result with the construction in \cite{ZHOU2024104037} to obtain either a $4.18$-EFX allocation or a $1.24$-proportional allocation for three agents.  For the future work, improving the ratio is an obvious open question. We also wonder if the discrete perfect partition can be further used in other problems.
\section*{Acknowledgments}
This work was supported by the National Natural Science Foundation of China (Grant Nos. 62472029 and 62172422) and Key Laboratory of Interdisciplinary Research of Computation and Economics (Shanghai University of Finance and Economics), Ministry of Education. Zhengyang Liu is the corresponding author.
%
%
%

%
\bibliographystyle{splncs04}
\bibliography{sample}

\appendix

\section{The correctness of \textbf{Algorithm 1}}
\begin{proof}
    The empty instance is immediate. Replacing the supplied $b_1$ by the maximum item value can only strengthen the guarantee. If $f_1(S)=b_1$, every subset is $f_1$-valid; the first-crossing rule in the algorithm gives an $f_2$-valid prefix because each item has value at most $b_2$.
    
    Otherwise let $T=f_1(S)$, $b=b_1=\max_{e\in S}f_1(e)$, $L=(T-b)/2>0$ and $H=L+b$. Let $k$ be the first index reached by the initial loop, $P=\{e_1,\ldots,e_k\}$ and $C=S\setminus P$. Since $f_1(S\setminus\{e_m\})=2L$, $k\le m-1$; first crossing gives $f_1(P)\in[L,H]$, and thus $f_1(C)\ge L$.
    
    If the loop has not stopped earlier, consider its windows through $i=k+1$. Every window tested by the second loop through $i=k+1$ has $f_1$-value in $[L,H]$. Indeed, if removing $e_i$ leaves value at least $L$, no item is added. Otherwise adding $e_{j+1}$ restores the lower bound because $f_1(e_{j+1})\ge f_1(e_i)$, and the new value is at most $L+b=H$. For $i\le k$, if $j=m$, the remainder contains $C$ and has value at least $L$, so the algorithm never accesses $e_{m+1}$ during these steps.
    
    At $i=k+1$, the window $W$ is contained in $C$ and contains all of $C$ except possibly $e_m$. To see this, if $k=m-1$ it is immediate. Otherwise $f_1(C\setminus\{e_m\})=T-f_1(P)-b\le L$, and $f_1(e_{m-1})>0$ since $T>b$ and the items are sorted. A window ending before $e_{m-1}$ would therefore have value below $L$, contradicting the invariant.
    
    Write $L_2=(f_2(S)-b_2)/2$ and $H_2=L_2+b_2$. If $f_2(P)>H_2$, then $f_2(W)\le f_2(C)<L_2$. If $f_2(P)<L_2$, then $f_2(W)\ge f_2(C)-b_2>L_2$. Between consecutive windows the $f_2$-value changes by at most $b_2$: one item is removed and at most one is added, each of value in $[0,b_2]$. Thus a test must fall in $[L_2,H_2]$ by $i=k+1$. The returned partition satisfies both interval conditions and hence the desired difference bounds.
    \end{proof}
\section{The correctness of Algorithm 3}
Since for every agent, $c_i(e)\leq \beta$, $A_1,A_2$ and $A_3$ are generated by goods-EF1 Round Robin algorithm, we have $c_i(A_i) \geq c_i(A_j)-\beta$ for all $i=1,2,3,j\neq i$

Then, in the step 2, by cyclic symmetry, it suffices to analyze both comparisons for agent 1; first consider $\frac{c_1(S_3\cup S_6)}{c_1(S_2\cup S_5)}$.
Firstly, according to the swap operation, $c_1(S_6)\leq c_1(S_5)$.
According to the result of step 1, $c_1(S_1\cup S_2)\geq c_1(S_3\cup S_4)-\beta$.
Meanwhile, according to the property of equal divide, 

\begin{align*}
c_1(S_2) &\geq \frac{c_1(S_1\cup S_2)-\beta}{2},\\
c_1(S_3) &\leq \frac{c_1(S_3\cup S_4)+\beta}{2} \leq \frac{c_1(S_1\cup S_2)+2\beta}{2}.
\end{align*}

Since $c_1(A_1) \geq c_1(A_2)-\beta$ and
$c_1(A_1) \geq c_1(A_3)-\beta$, we have $c_1(A_1) \geq \frac{1-2\beta}{3}$,
and $c_1(S_2\cup S_5) \geq c_1(S_2) \geq \frac{\frac{1-2\beta}{3}-\beta}{2}$.

Hence, we have that $c_1(S_2)+\frac{3\beta}{2}\geq c_1(S_3)$. That is, $\frac{c_1(S_3\cup S_6)}{c_1(S_2\cup S_5)} \leq \frac{c_1(S_2\cup S_5)+\frac{3\beta}{2}}{c_1(S_2\cup S_5)}=1+\frac{\frac{3\beta}{2}}{c_1(S_2\cup S_5)} < 1+\frac{\frac{3\beta}{2}}{\frac{\frac{1-2\beta}{3}-\beta}{2}}=1+\frac{9\beta}{1-5\beta}=\frac{1+4\beta}{1-5\beta}$.
For the comparison with agent 3, write $a_j=c_1(A_j)$ and note that $a_3\le a_1+\beta$ and $a_1+a_2+a_3=1$. Equal divide gives $c_1(S_3)\le c_1(S_4)+\beta$ and $c_1(S_1)\ge(a_1-\beta)/2$. The swap gives $c_1(S_6)\le a_3/2\le c_1(S_1)+\beta$. Thus $c_1(S_3\cup S_6)\le c_1(S_1\cup S_4)+2\beta$.

Also $a_3\le(1+\beta)/2$, so $a_1+a_2\ge(1-\beta)/2$. Equal divide gives $c_1(S_1\cup S_4)\ge(a_1+a_2-2\beta)/2\ge(1-5\beta)/4>0$. Consequently the reverse-direction ratio is at most $1+8\beta/(1-5\beta)=(1+3\beta)/(1-5\beta)\le(1+4\beta)/(1-5\beta)$.

Hence, the result holds.
\section{The correctness of Algorithm 6}
\paragraph{Case 1: $u \neq v$.} agent 2 and agent 3 both get their favorite bundle, and agent 1 is EFX towards $S_1,S_2,S_3$ because of EFX-Identical algorithm.
When $u=v$, which means agent 2's favorite bundle is the same as agent 3's, we need to do more delicate adjustment.
\paragraph{Case 2: $c_2(S_u) \geq \beta$.}
We analyze the envy rate for each agent. For agent 2, since $S_t$ is  one of the bundle in $S_1,S_2,S_3$ other than $S_u$ which minimize $c_3(S_t)$, $c_2(X_2) \leq \frac {c_2(M\setminus S_u))}{2}\leq \frac{1-\beta}{2}$. Moreover, he is envy free towards another bundle besides $S_u$, and $\frac{c_2(X_2)}{c_2(S_u)}\leq \frac{1-\beta}{2\beta}=\alpha$, which means agent 2 is $\alpha$-EFX towards the other 2 agents.
Agent 3 gets her favorite bundle, so he will not envy anyone.
For agent 1, she is EFX towards $S_1,S_2,S_3$ due to the EFX-Identical algorithm.
\paragraph{Case 3: $c_2(S_u)<\beta$.}
\paragraph{Case 3.1: $c_3(S_u)+c_3(e)\geq 3(c_3(S_t)-c_3(e))$.} We have $$4c_3(e)\geq 3c_3(S_t)-c_3(S_u)$$meanwhile $c_3(S_t)\geq c_3(S_u)$ therefore $$2c_3(e)\geq c_3(S_t)$$$$c_3(S_t)< 2\beta <\frac{1}{3}$$Agent 3 get a bundle that is proportional.
Agent 2 get his favorite bundle so he is proportional as well.
For agent 1, since $S_1,S_2,S_3$ is generated by EFX-Identical algorithm, $c_1(S_i) \in [\frac{1-2\beta}{3},\frac{1+2\beta}{3}]$, then whichever bundle agent 1 get, he is invariably $(1+2\beta)$-proportional. Therefore, we obtain a $1+2\beta$-prop allocation.

\paragraph{Case 3.2: $c_3(S_u\cup e)< 3c_3(S_t\setminus e)$.} In the following inequalities, $S_u$, $S_t$, and $S'$ denote their values before the transfer. This indicates that $\frac{c_3(S_u\cup e)}{c_3(S_t\setminus e)}<3$. In the last branch (Line 24--29), we also have $c_3(S')\geq c_3(S_t)$, hence $\frac{c_3(S_u\cup e)}{c_3(S'\setminus e)}\leq \frac{c_3(S_u\cup e)}{c_3(S_t\setminus e)}<3$, which means agent 3 is $3$-EFX towards other agents.
For agent 2, after the transfer he receives the less costly of the other two bundles, while $c_2(S_u\cup\{e\})\ge\beta$, where $S_u$ denotes its pre-transfer value. His EFX ratio is therefore at most $(1-\beta)/(2\beta)=\alpha$.
For agent 1, we can notice that after transferring $e$ to $S_u$, $c_1(S_i)\geq \frac{1-2\beta}{3}-\beta=\frac{1-5\beta}{3}$. Besides, for any bundle $S$ other than $S_u$, $c_1(S) \leq \frac{1+2\beta}{3}$, since agent 1 will not get $S_u$, the envy rate of him is at most $\frac{1+2\beta}{1-5\beta}<\frac{1+4\beta}{1-5\beta}=\alpha$.
We obtain an $\alpha$-EFX allocation.

\end{document}